\documentclass{article}
\usepackage{float}
\usepackage{graphicx}
\usepackage{float}
\usepackage{amsmath}
\usepackage{amsfonts}
\usepackage{amssymb}
\usepackage[left=2.5cm,right=2.5cm,top=2.5cm,bottom=2.5cm]{geometry}
\usepackage{booktabs}
\usepackage{multirow}
\usepackage{subcaption}
\usepackage{authblk}

\usepackage{natbib}
\usepackage{hyperref}
\hypersetup{
    colorlinks,
    citecolor=blue,
    filecolor=black,
    linkcolor=blue,
    urlcolor=blue
}
\usepackage{bm}
\usepackage{xcolor}
\usepackage{tikz}
\usetikzlibrary{arrows.meta, positioning, fit, backgrounds}

\title{How Predictable Are Daily Physical Activity Trajectories? A Deep Functional Mixed-Effects Analysis of NHANES Accelerometry}

\author[1,2]{Mateo C\'amara\thanks{Mateo C\'amara and Marcos Matabuena contributed equally to this work.}}
\author[3]{Ruoyu Wang}
\author[2]{Marcos Matabuena\thanks{Corresponding author: \texttt{marcos.matabuena@mbzuai.ac.ae}.}}

\affil[1]{Signal Processing Applications Group, Universidad Polit\'ecnica de Madrid}
\affil[2]{Mohamed bin Zayed University of Artificial Intelligence (MBZUAI)}
\affil[3]{Department of Statistics and Data Science, Tsinghua University}

\date{}

\begin{document}

\maketitle


\begin{abstract}
Digital health time series, such as minute-by-minute physical activity trajectories measured by accelerometers, offer unprecedented opportunities to characterize individual behavior and improve population health. Digital health trajectories are often collected at high temporal resolution over multiple days, resulting in a data structure that is both functional and multilevel.  However, existing approaches often rely on linear functional mixed-effects models, which may be insufficiently flexible to capture nonlinear associations between individual characteristics and longitudinal activity patterns. In this paper, we introduce LMMNN, a deep learning framework for multilevel functional data that accommodates nonlinear fixed effects and subject-specific random effects. The framework combines neural network modeling with an optimization-based smoothing procedure to obtain regularized, smooth functional predictions. Our work is motivated by the challenge of characterizing how well demographic, anthropometric, and laboratory characteristics predict daily physical activity trajectories in the 2011–2014 National Health and Nutrition Examination Survey (NHANES). The application includes approximately 10,300 participants, each contributing between six and ten days of triaxial accelerometer measurements. In held-out test data, LMMNN outperforms both linear functional mixed-effects models and neural network models without random effects. Our results demonstrate the value of combining nonlinear fixed effects with subject-specific random effects for modeling heterogeneity in wearable-derived physical activity trajectories and improving personalized prediction.
\end{abstract}

\section{Introduction}
\label{sec}

Modern digital health studies increasingly rely on high-frequency time-series data collected by wearable and mobile devices \cite{karas2019accelerometry, matabuena2023estimating, crainiceanu2024functional, 10.1214/26-AOAS2139}. Physical activity measurements from accelerometers, for example, are typically recorded over multiple monitoring days, yielding data that are inherently functional and multilevel: each individual day data forms a functional trajectory indexed by time of day, and multiple such trajectories are observed for each individual. Physical activity trajectories are a clinically important example because daily activity patterns are closely linked to functional capacity, healthy aging, and major health outcomes \cite{gabet2026gait}. 

Large population-based studies, including the National Health and Nutrition Examination Survey (NHANES)~\citep{nhanes2024,leroux2019organizing} and the UK Biobank~\citep{doherty2017large}, have made accelerometry data widely available for population health research. Early analyses of NHANES quantified objectively measured physical activity in the United States~\citep{troiano2008physical}. More recent studies have investigated associations between accelerometer-derived physical activity and mortality. For example, \citet{saintmaurice2020steps} examined the relationship between daily step counts and mortality using NHANES 2003--2006, while \citet{leroux2024mortality} evaluated the predictive value of activity volume and circadian patterns alongside conventional risk factors using NHANES 2011--2014 wrist accelerometry data. Together, these studies demonstrate the health relevance of accelerometer-derived measurements. However, predicting health outcomes from physical activity and predicting physical activity trajectories from individual characteristics are fundamentally different clinical and  statistical problems.

The timing and organization of physical activity throughout the day are also important. Using NHANES 2011--2014 data, \citet{shim2023activity} identified distinct 24-hour activity profiles associated with inflammation, biological age, and mortality, highlighting the importance of analyzing complete daily trajectories rather than relying solely on total activity. Repeated daily measurements also provide an opportunity to distinguish individual activity patterns from day-to-day variability. To account for this multilevel structure, \citet{cui2023fastmfpca} developed scalable multilevel functional data analysis methods, while \citet{zhou2025nhanes} investigated repeated active and inactive periods and their associations with mortality. Although these studies provide important insights into physical activity patterns and their health associations, our focus is on predicting held-out daily activity trajectories.

Distributional approaches to NHANES accelerometry provide an important methodological foundation. \citet{matabuena2023surveyregression} extended nonparametric regression to activity distributions from complex surveys, accounting for sampling weights while preserving information across activity intensity levels. More recently, \citet{matabuena2025activityprofiles} used partially linear Fr\'echet regression to predict distributional activity profiles from participant characteristics. Although distributional representations capture the amount of time spent at different activity levels, they do not preserve the temporal ordering of activity throughout the day. In contrast, our goal is to predict complete daily activity trajectories and investigate how much predictive information is provided by baseline participant characteristics and previously observed days. 

Functional regression provides a natural framework for this problem, as the response is an entire daily physical activity trajectory~\citep{ramsay2005functional,wang2016functional,morris2015functional}. More generally, functional regression extends classical regression to settings where predictors, responses, or both are functions~\citep{goldsmith2011penalized}. When multiple functional observations are available for each participant, functional mixed-effects models account for the multilevel structure by separating population-level effects from subject-specific and day-to-day variation. Important methodological developments include wavelet-based functional mixed models~\citep{morris2006wavelet}, multilevel functional principal component analysis~\citep{crainiceanu2009generalized,di2009multilevel}, and computationally efficient inference for functional random-effects models in large human health studies~\citep{cui2021fast, xiao2026jointmodelingconditionalmean}. Recent work for multilevel linear functional models by \citet{ghosal2026selection} has also considered the joint selection of fixed and random functional effects using NHANES physical activity data, allowing covariate associations to vary throughout the day.

Functional mixed-effects models extend classical linear mixed-effects models~\citep{laird1982random,verbeke2000linear,pinheiro2000mixed} by separating population-level effects from subject-specific variation. This distinction is particularly important in accelerometry studies, where multiple daily trajectories are recorded for each participant. However, conventional mixed-effects models often rely on linear specifications that may not adequately capture nonlinear relationships between individual characteristics and daily activity patterns. Deep learning offers greater flexibility for modeling nonlinear associations~\citep{lecun2015deep,goodfellow2016deep}, but standard neural networks do not explicitly account for dependence between repeated observations. To address this limitation, \citet{simchoni2023integrating} introduced LMMNN, which combines neural networks with Gaussian random effects and estimates model parameters through maximum likelihood. Related approaches include Bayesian deep generalized linear mixed models~\citep{tran2020bayesian} and neural networks for nonlinear functional regression~\citep{rao2023modern}. Motivated by these developments, we investigate whether combining deep learning with functional random effects improves the prediction of daily physical activity trajectories in NHANES 2011-2014 dataset.

Beyond improving predictive accuracy, our main goal is to understand individual heterogeneity in daily physical activity patterns through personalized functional prediction. In particular, we investigate how much of the variation in daily activity trajectories can be explained by individual characteristics and how much additional predictive information is provided by previous monitoring days. Addressing these questions requires a flexible framework that captures nonlinear population-level associations and subject-specific functional random effects. To this end, we extend deep learning mixed-effects models to functional responses using a scalable pointwise estimation approach that allows parallel computation without specifying a temporal covariance structure.

The paper makes four main contributions. First, we formulate the prediction of NHANES accelerometry trajectories as a multilevel functional regression problem, using baseline characteristics and temporal covariates to predict daily activity patterns. Second, we extend the deep learning mixed-effects framework of \citet{simchoni2023integrating} to functional responses and compare its predictive performance with linear functional mixed-effects models and neural networks without random effects. Third, we develop a computationally efficient smoothing procedure based on constrained convex optimization to obtain smooth, nonnegative activity trajectories that satisfy training-derived nighttime bounds. Fourth, our empirical analysis examines the relative contributions of nonlinear population-level effects and subject-specific random effects, showing that both improve prediction, with the benefits of personalization varying across individuals and times of day. A complementary simulation study, presented in the Supplemental Material, evaluates the proposed methods under controlled data-generating mechanisms with known random-effects structures.

\paragraph{Problem definition.}
Let \(Y_{ij}(t)\) denote the physical activity trajectory of participant \(i\) on day \(j\), for \(i=1,\ldots,n\), \(j=1,\ldots,n_i\), and \(t\in[0,24]\), with time measured in hours since midnight. Write \(\mathbf X_i\) for baseline demographic, anthropometric, physiological, and laboratory characteristics, and \(\mathbf X_{ij}\) for the full predictor vector, which includes \(\mathbf X_i\) and any day-specific covariates.  We consider the following functional non-linear random effect model:

\begin{equation*}
Y_{ij}(t)=f_t(\mathbf X_{ij})+b_i(t)+\varepsilon_{ij}(t).
\end{equation*}
\noindent Here \(f_t(\mathbf X_{ij})\) is the population mean at time \(t\) conditional on the predictors, \(b_i(t)\) is the participant-specific deviation shared across days, and \(\varepsilon_{ij}(t)\) is the remaining day-specific variation. The subscript in \(f_t\) allows the covariate relationship to change over the day. When only baseline characteristics are used, \(\mathbf X_{ij}=\mathbf X_i\). We seek to predict daily trajectories both from the population mean and, for previously observed participants.


\section{Case Study: NHANES 2011-2014 Physical Activity Data}
\label{sec:case_study}

\begin{figure}[ht!]
    \centering
    \includegraphics[width=\linewidth]{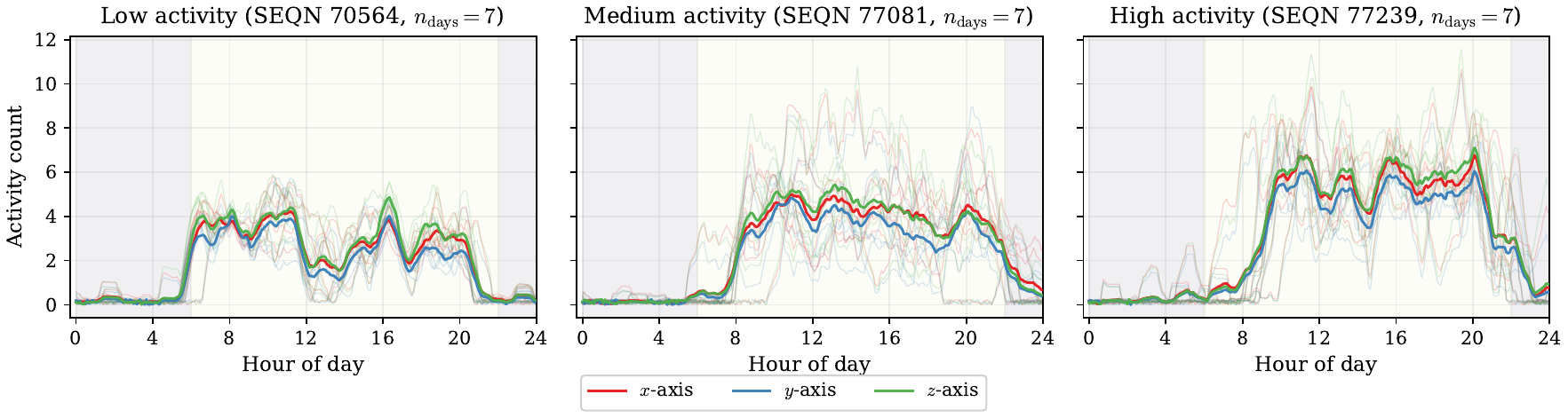}
    \caption{Repeated daily tri-axial accelerometry trajectories for three NHANES participants representing low, medium, and high activity levels. Each panel corresponds to one participant. Solid lines represent average activity. Shaded lines show the observed trajectories across all available monitoring days. The shaded background represents nighttime, whereas the clear background represents daytime. }
    \label{fig:nhanes_repeated_trajectories}
\end{figure}

The goal of this study is to examinate the prediction limit  of daily physical activity trajectories relative to existing functional linear mixed-effects models, using minute-level wrist-worn accelerometry data from the 2011–2014 cycles of the National Health and Nutrition Examination Survey (NHANES)~\citep{nhanes2024,leroux2019organizing}. In addition to accelerometry-based measures of physical activity, NHANES collects extensive participant-level information through interviews, physical examinations, and laboratory assessments, making it a valuable large-scale digital health resource for population-level studies of physical activity. Physical activity was measured quasi-continuously under free-living conditions for approximately 6 to 10 days using wrist-worn triaxial ActiGraph GT3X+ accelerometers, with activity recorded along each of the three accelerometer axes.

We use accelerometry data from the 2011–2012 and 2013–2014 NHANES cycles (G and H), processed by the Centers for Disease Control and Prevention (CDC) into minute-level Monitor-Independent Movement Summary (MIMS) units. Participants were asked to wear an accelerometer continuously on their nondominant wrist for seven consecutive days, including during sleep. The publicly available data include axis-specific MIMS measurements, data quality indicators, and predicted wear status~\citep{cdc2022paxmin}. MIMS is an open-source measure of movement designed to improve comparability across accelerometer devices~\citep{john2019mims}. It quantifies movement rather than directly measuring energy expenditure or physical activity intensity. Following our previous work \cite{matabuena2023surveyregression, matabuena2025activityprofiles}, we include only days with at least 10 hours of valid accelerometry measurements, consistent with the criteria of \citet{troiano2008physical}.

 To obtain smooth daily activity profiles while preserving their diurnal patterns, we first apply a trailing 60-minute moving average to the minute-level recordings and then aggregate the filtered values into non-overlapping 5-minute intervals. This produces 288 observations per day for each accelerometer axis, with each observation representing the average filtered activity within the corresponding interval. The initial smoothing reduces short-term fluctuations that are difficult to predict from baseline characteristics, allowing us to focus on sustained activity patterns. Consequently, all reported \(R^{2}\) values refer to the smoothed trajectories rather than the original measurements, which are expected to be less predictable. Throughout the analysis, we fit separate prediction models for the \(x\)-, \(y\)-, and \(z\)-axis trajectories.

The final analysis is restricted to participants with complete covariate
information and at least six valid days of accelerometry data. Of the 14,693
participants with available accelerometry recordings, \(n=10{,}308\) satisfied
these inclusion criteria and were retained for analysis. Figure~\ref{fig:nhanes_repeated_trajectories} illustrates the repeated-measures
structure of the accelerometry data for three participants with complete daily
activity trajectories, selected to represent low, moderate, and high overall
levels of physical activity. Within each panel, the thin lines represent
activity trajectories recorded on individual monitoring days, whereas the
highlighted curve summarizes the participant-specific activity pattern. The figure illustrates three important features of the data. First, the trajectories exhibit a common diurnal pattern, with low activity during nighttime hours and higher activity during waking hours. Second, substantial heterogeneity is present both between participants and across monitoring days within the same participant. Third, physical activity varies nonlinearly over the course of the day in both intensity and temporal pattern. The combination of repeated functional observations, shared temporal structure, and participant-specific variability motivates the development of the proposed deep functional mixed-effects model.

The predictors include basic participant characteristics, such as age, sex, and anthropometric measurements, along with physiological and laboratory variables collected by NHANES. We also include temporal variables derived from the accelerometry data, namely monitoring day, weekend status, hour of the day, and the 5-minute interval within each hour. Participant-level characteristics help explain differences between individuals, while temporal variables capture daily activity patterns shared across participants. In the main analysis, we use a reference covariate set, denoted C2, comprising demographic and anthropometric characteristics, three physiological markers, and four temporal variables, for a total of $p=11$ predictors. We also consider two alternative sets in Appendix $C$. The smaller set, C1, includes basic individual characteristics and temporal variables, while the larger set, C3, extends C2 by adding standard serum biochemistry measurements available in NHANES. Table~\ref{tab:nhanes_covariates} summarizes the covariates included in each set.


We do not impute missing data. For each analysis, participants with missing values in any required baseline covariate are excluded. Continuous baseline covariates are standardized using the mean and standard deviation calculated from the training set, while binary and ordinal variables are kept on their original scales. Physical activity measurements are modeled in their original aggregated units, so predictions remain directly interpretable.

After preprocessing, the data are organized in long format, with one observation per participant, day, and time interval. Each observation contains the participant identifier, monitoring day, time of day, participant-level and temporal covariates, and the corresponding activity measurement for a given accelerometer axis. This dataset is used consistently across all models in the NHANES analysis.

\begin{table}[ht!]
\centering
\small
\setlength{\tabcolsep}{4pt}
\renewcommand{\arraystretch}{0.9}
\caption{Variables included in the NHANES predictor sets. The main analysis uses C2 ($p=11$), while Appendix~\ref{app:covariate-sensitivity} considers C1 ($p=8$) and C3 ($p=48$). All sets include four temporal variables.}
\label{tab:nhanes_covariates}
\begin{tabular}{lllccc}
\toprule
Type & NHANES codes & Variables & C1 & C2 & C3 \\
\midrule
Demographic/anthropometric
 & RIAGENDR, RIDAGEYR & Sex, age
 & \checkmark & \checkmark & \checkmark \\
 & BMXWT, BMXHT & Weight, height
 & & & \\
Physiological
 & MGDCGSZ, BPXSY1, BPXDI1 & Grip strength, BP
 & & \checkmark & \checkmark \\
Serum biochemistry
 & LBXS*, LBDS* & 37 serum markers
 & & & \checkmark \\
\midrule
Temporal
 & WEEKEND, PAXDAYM & Weekend, day
 & \checkmark & \checkmark & \checkmark \\
 & hour, slot & Hour, slot
 & & & \\
\midrule
\multicolumn{3}{l}{\textbf{Total predictors} ($p$)}
 & \textbf{8} & \textbf{11} & \textbf{48} \\
\bottomrule
\end{tabular}
\end{table}

\section{Mathematical Framework}
\label{sec:model}

\subsection{Functional Mixed-Effects Model}
\label{sec:fmem}


Let \(Y_{ij}(t)\) denote the physical activity trajectory of individual \(i\) on
day \(j\), observed over time of day \(t\in[0,24]\), for \(i=1,\dots,n\) and
\(j=1,\dots,n_i\). For each individual, we observe a vector of baseline
covariates \(\mathbf{X}_i\in\mathbb{R}^p\), including demographic,
anthropometric, physiological, and laboratory measurements. Additional
covariates may vary across days; we collect all fixed-effect predictors
available for individual \(i\) on day \(j\) into the vector
\(\mathbf{X}_{ij}\). Our objective is to predict the daily functional outcome
\(Y_{ij}(t)\) from \(\mathbf{X}_{ij}\), while accounting for the multilevel
dependence induced by repeated days within individuals. To capture nonlinear
covariate effects together with subject-specific deviations, we consider the
functional nonlinear mixed-effects model
\begin{equation}
Y_{ij}(t)
=
f_t(\mathbf{X}_{ij})
+
b_i(t)
+
\varepsilon_{ij}(t),
\qquad t\in[0,24],
\label{eq:fmem}
\end{equation}
\noindent where \(f_t(\cdot)\) denotes an unknown nonlinear regression function
describing the population-level relationship between the covariates and
physical activity at time \(t\), \(b_i(t)\) is a subject-specific functional
random intercept, and \(\varepsilon_{ij}(t)\) is a day-specific residual
process. In the present application, we focus on a functional random-intercept
structure, although the formulation can be extended to include additional
functional random effects, such as random slopes. Importantly, the estimation
procedure described below does not require specification of a parametric
covariance structure across the functional domain.

Direct estimation of model~\eqref{eq:fmem} is challenging because the response
and the subject-specific random effects are functional objects, and the
population-level regression function is allowed to be nonlinear. Our estimation
strategy is motivated by the fast univariate inference (FUI) framework of
\citet{cui2021fast}, which reduces a functional mixed-effects problem to a
collection of scalar mixed-effects models evaluated over a dense grid of the
functional domain, followed by regularization across the domain. Whereas FUI
was originally developed for models with conventional linear fixed effects,
here we replace the pointwise linear predictor by a flexible deep neural
network architecture.

 Let \(T_m=\{t_1,\ldots,t_m\}\subset [0,24)\) denote an equally spaced grid of
time points. At each \(t_s \in T_m \), we fit the pointwise nonlinear mixed-effects
model
\begin{equation}
Y_{ij}(t_s)
=
f_{\mathrm{DNN}}\left(
\mathbf{X}_{ij};\boldsymbol{\theta}_s
\right)
+
b_i(t_s)
+
\varepsilon_{ij}(t_s),
\qquad s=1,\dots,m,
\label{eq:pointwise-nlmm}
\end{equation}
\noindent where \(f_{\mathrm{DNN}}(\cdot;\boldsymbol{\theta}_s)\) is a neural network with
point-specific parameters \(\boldsymbol{\theta}_s\). Here
\(f_{\mathrm{DNN}}(\cdot;\boldsymbol{\theta}_s)\) plays the role of the unknown
population-level function \(f_{t_s}(\cdot)\) in~\eqref{eq:fmem}. Thus, we fit a separate scalar nonlinear mixed-effects model at each time point, allowing all models to be estimated independently and in parallel.

For each \(t_s  \in T_m  \), we consider deep learning model with random effect proposed by \citet{simchoni2023integrating}, which estimates the neural-network mean through a Gaussian mixed-model likelihood. The likelihood is constructed across participants and their repeated days at a fixed time, rather than across time points. Conditional on the observed covariates, assume
\[
b_i(t_s)\sim N\{0,\tau_b^2(t_s)\},\qquad
\varepsilon_{ij}(t_s)\sim N\{0,\sigma_\varepsilon^2(t_s)\},
\]
with independent participants, residuals independent across days at this bin, and random intercepts independent of the residuals. Both components have conditional mean zero. Residuals at different times within a day need not be independent. The pointwise objectives do not require a covariance model across time; regularity across different time points are addressed by the postprocessing step below.

\subsection{Postprocessing Step}
\label{subsec:postprocessing}

Fitting separate models at each time point allows the predictions to capture changes in daily activity patterns but may introduce irregularities between adjacent time bins. We address this through a postprocessing step that smooths the predicted trajectories rather than the neural-network parameters, preserving their direct functional interpretation.

For participant $i$ and a held-out day $j\in\mathcal J_i^{\mathrm{test}}$, we collect the predictions over the $m=288$ time bins as
\[
\widehat{\boldsymbol{\mu}}_{ij}
=
\left(
\widehat{\mu}_{ij}(t_1),
\dots,
\widehat{\mu}_{ij}(t_m)
\right)^{\top}
\in\mathbb{R}^{m},
\qquad
\widehat{\mu}_{ij}(t_s)
=
f_{\mathrm{DNN}}\!\left(\mathbf{X}_{ij};\widehat{\boldsymbol{\theta}}_s\right)
+
\widehat{b}_i(t_s).
\]
We obtain a regularized trajectory by solving, for $\lambda\geq0$,
\begin{equation}
\widetilde{\boldsymbol{Y}}_{ij,\lambda}
=
\operatorname*{arg\,min}_{\mathbf{u}\in\mathbb{R}^{m}}
\left\{
\frac{1}{2}\sum_{s=1}^{m}
\bigl[u_s-\widehat{\mu}_{ij}(t_s)\bigr]^2
+
\lambda\sum_{s=2}^{m-1}
\bigl|u_{s-1}-2u_s+u_{s+1}\bigr|
\right\},
\label{eq:postprocessing-tv}
\end{equation}
subject to
\[
u_s\geq0\quad(s=1,\ldots,m),\qquad
u_s\leq c_i^{\mathrm{night}}\quad(s\in\mathcal K_{\mathrm{night}}).
\]
The first term preserves agreement with the original predictions, while the second penalizes changes in slope, encouraging piecewise-linear trajectories. The parameter $\lambda$ controls the degree of smoothing without imposing a temporal covariance structure.

The constraints ensure nonnegative predictions and limit nighttime activity based on each participant's training observations. Specifically, we define
\[
\mathcal K_{\mathrm{night}}=\{s:t_s\in[0,6)\},
\qquad
c_i^{\mathrm{night}}
=
Q_{0.95}\bigl(
\{y_{i\ell s}:\ell\in\mathcal J_i^{\mathrm{train}},
\ s\in\mathcal K_{\mathrm{night}}\}
\bigr).
\]
The nighttime interval is fixed rather than estimated from individual sleep patterns, and the 95th percentile limits the influence of unusually high observations. No held-out responses are used to construct these constraints. The objective is strictly convex, ensuring a unique solution. Introducing auxiliary variables satisfying
\[
v_s\geq u_{s-1}-2u_s+u_{s+1},\qquad
v_s\geq-(u_{s-1}-2u_s+u_{s+1})
\]
yields a quadratic program with linear constraints, which we solve using Gurobi~\citep{gurobi}. Each problem involves $m=288$ trajectory values and $m-2$ auxiliary variables. Since participant-day trajectories are processed independently, optimization can be parallelized without retraining the neural networks. We select $\lambda$ separately for each model and accelerometer axis from
\[
\{0,0.1,0.5,1,2,5,10,25,50,100,250,10^3,5\times10^3,10^4\}.
\]

The optimal value maximizes validation $R^2$ using only training days and is then fixed for test prediction. The same procedure is applied to all competing models. At $\lambda=0$, only the constraints modify the predictions, while larger values encourage smoother trajectories. This approach provides a computationally efficient way to control prediction smoothness without using held-out test responses.

\begin{figure}[t]
    \centering
    \includegraphics[width=\linewidth]{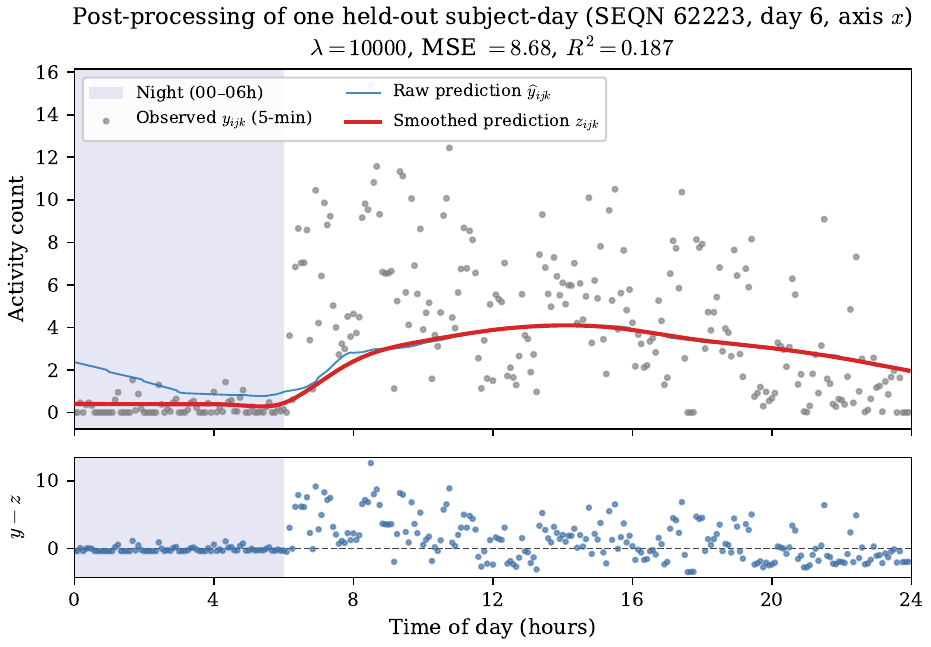}
    \caption{Raw and postprocessed predictions for a representative participant, shown alongside the observed activity trajectory.}
    \label{fig:smoothing}
\end{figure}

Figure~\ref{fig:smoothing} illustrates the adjustment. Its benefit is modest here because the response has already been filtered with a rolling mean. We report raw and postprocessed performance separately so that improvements from fitting the model can be distinguished from those obtained by regularizing its predictions.

\subsection{Survey-weighted estimation}
\label{subsec:weighted_estimation}

Unequal sampling probabilities can affect regression estimates when selection remains associated with the outcome after conditioning on the predictors. For multilevel data, \citet{pfeffermann1998weighting} developed weighted estimation methods that account for selection probabilities at different sampling stages, while \citet{rabehesketh2006survey} extended pseudolikelihood methods to generalized multilevel models, incorporating survey stratification and clustering into variance estimation. Prior studies highlight the importance of distinguishing survey-weighted estimation from design-based inference.

Survey-weighted methods have also been developed for nonlinear prediction, including neural networks for diabetes screening in NHANES~\citep{matabuena2026diabetessurvey}. For functional data, \citet{cardot2010designfpca} incorporated survey weights into functional principal component analysis, while \citet{smirnova2024surveysofr} and \citet{koffman2025surveyfosr} developed survey-aware functional regression methods. Related work has considered nonparametric regression for distribution-valued NHANES activity data under complex survey designs~\citep{matabuena2023surveyregression}. 

In our analysis, we use NHANES participant weights (\texttt{WTINT2YR}) to account for unequal selection probabilities, nonresponse adjustments, and population calibration. Let $a_i$ denote the weight for participant $i$. In mixed-effects models, $a_i$ multiplies the participant-level marginal log-likelihood after integrating over the random effects. For models without random effects, the same weights are incorporated into the squared-error loss. Repeated days are treated as within-participant observations rather than separate sampling units.



\section{NHANES Accelerometry Data Results}
\label{sec:nhanes_data}
\subsection{Model specification}
\label{subsec:model_specification}

Let \(Y_{ij}(t)\) denote the activity count for participant \(i=1,\ldots,n\),
day \(j=1,\ldots,n_i\), and time \(t\in[0,24]\), with covariates \(X_{ij}\in \mathbb{R}^{p}\).
We work within the functional framework
\[
Y_{ij}(t)=\mu(t,X_{ij})+b_i(t)+\varepsilon_{ij}(t),
\qquad t\in[0,24],
\]
where \(\mu(t,X_{ij})\) is the population-level mean, \(b_i(t)\) is an
optional participant-specific functional random intercept, and
\(\varepsilon_{ij}(t)\) is a mean-zero residual process.

\paragraph{Primary method: pointwise fitting.}
Our primary method reduces the functional regression to a collection of
univariate regressions on the 5-minute grid \(t_s=s/12\), \(s=0,\ldots,287\):
\[
Y_{ij}(t_s)=f_{\theta_s}(X_{ij})+b_i(t_s)+\varepsilon_{ij}(t_s).
\]
Each bin has its own fitted mean and individual correction. The models can be trained separately and in parallel, without specifying a covariance function across time. No smoothing is imposed on the grid-level effects during fitting; postprocessing acts on the completed predictions. \paragraph{Alternative: global fitting with a scalar random intercept.}
As an alternative, we consider a standard nonlinear mixed-effects model that accounts for repeated measurements without explicitly modeling the functional structure of the response. A single neural network is fitted to all observations, with time included as an additional predictor,
\[
\mu(t,X_{ij})=f_{\theta}(t,X_{ij}),
\]
and a scalar random intercept $b_i\sim\mathcal N(0,\sigma_b^2)$ for each participant. This approach accounts for within-participant dependence but assumes that individual deviations are constant throughout the day. In contrast, our primary functional model allows subject-specific random effects $b_i(t_s)$ to vary over time. This comparison evaluates the benefit of explicitly modeling the functional structure of repeated daily activity measurements.

\subsection{Competing models}
\label{subsec:models}

All four models in the main comparison use the primary pointwise specification
and differ only in whether the mean is linear or nonlinear and whether the
functional random intercept \(b_i(t_s)\) is included. \texttt{Linear} sets
\(f_{\theta_s}(X_{ij})=X_{ij}^{\top}\beta_s\) without \(b_i(t_s)\);
\texttt{LMM} retains the linear mean and adds \(b_i(t_s)\); \texttt{MLP}
replaces the linear mean with a neural network \(f_{\theta_s}(X_{ij})\) without
\(b_i(t_s)\); and \texttt{LMMNN} combines \(f_{\theta_s}(X_{ij})\) with
\(b_i(t_s)\). Contrasting \texttt{MLP} with \texttt{Linear}, and
\texttt{LMMNN} with \texttt{LMM}, isolates the contribution of nonlinear
population-level modeling. Contrasting \texttt{LMM} with \texttt{Linear}, and
\texttt{LMMNN} with \texttt{MLP}, isolates the contribution of
participant-specific functional random intercepts.

\subsection{Results}
\label{sec:main_results}

\subsubsection{Summary of results}

\begin{figure}[t]
    \centering
    \includegraphics[width=\linewidth]{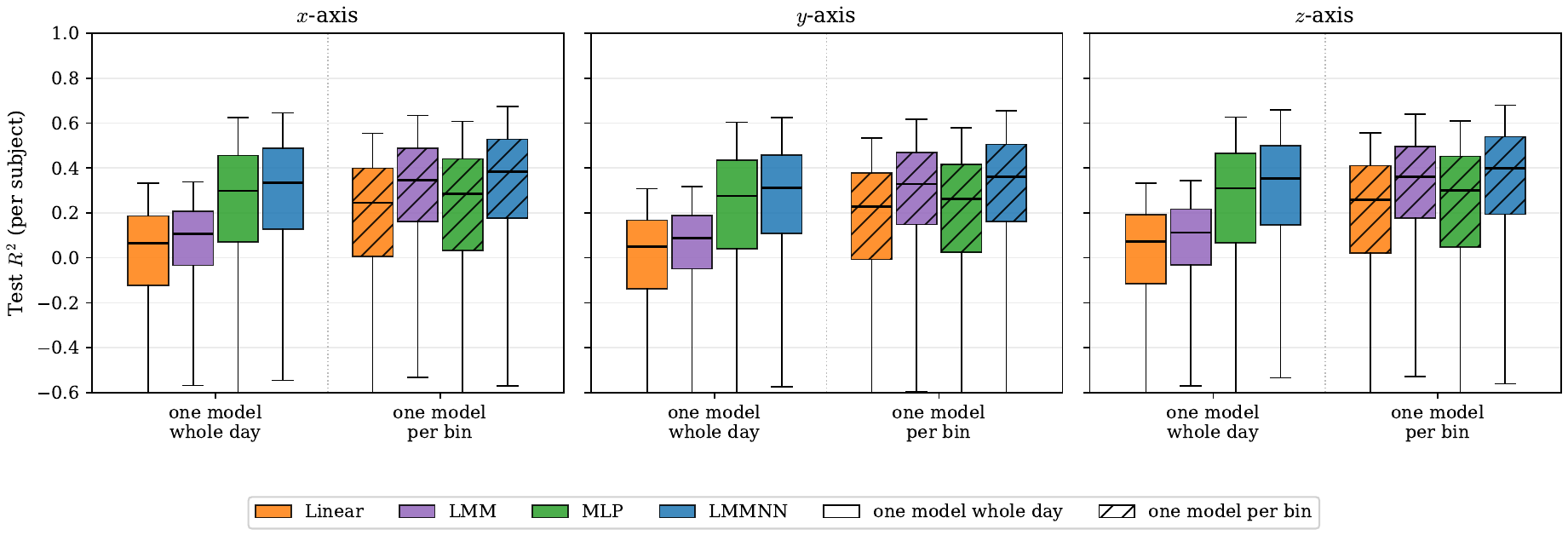}
    \caption{Per-participant test \(R^2\) on the three accelerometer axes
    (covariate set C2, cohorts G and H averaged). Each box summarises the
    participants; whiskers span the 5th to the 95th percentile and the line
    is the median. Left of each panel: the four models described in this
    section, fitted once for the whole day. Right (hatched): the same models
    fitted per five-minute bin, each mixed model with its own intercept in
    every bin (Appendix
     B). Among whole-day models, the
    ranking \texttt{LMMNN}, \texttt{MLP}, \texttt{LMM}, \texttt{Linear} holds
    on every axis; per bin, the two models with a random intercept move ahead
    of the two without one.}
    \label{fig:nhanes_main_results}
\end{figure}

Table~\ref{tab:nhanes_main_results} compares test $R^2$ for the four model classes under whole-day and pointwise fitting. LMMNN performs best in both regimes on all three axes, but the ordering of the remaining models depends on how time is represented. Whole-day fits rank LMMNN, MLP, LMM, and Linear; pointwise fits rank LMMNN, LMM, MLP, and Linear. For the primary pointwise models, postprocessed LMMNN reaches $R^2=0.450$, 0.440, and 0.477 on axes $x$, $y$, and $z$. The corresponding LMM values are 0.418, 0.410, and 0.444, so the neural mean adds approximately 0.03 in $R^2$ after individual effects are included. Adding individual effects to MLP gives a larger increase: its postprocessed values are 0.312, 0.302, and 0.335. Both components help, with the larger contrast coming from personalization in this regime. For whole-day fits, the neural mean contributes more: LMMNN reaches 0.397, 0.386, and 0.428 after postprocessing, compared with 0.216, 0.203, and 0.224 for LMM. These differences also reflect the greater ability of the network to represent the daily pattern when time enters a shared model. The contrasts should therefore be interpreted within their temporal specification. The $z$-axis has the highest pooled $R^2$. Postprocessing gives small additional gains, especially for the independently fitted pointwise networks. Figure~\ref{fig:nhanes_main_results} shows how performance varies across participants; the paired comparisons below assess who benefits from the individual correction.

\begin{table}[t]
\centering
\caption{Test \(R^2\) on the NHANES test rows, covariate set C2, cohorts G and
H averaged. ``Raw'' is the model output, as recorded at fitting time.
``Smoothed'' applies the smoother 
to each predicted day. All models use the same split, the same stopping rule
(Section~\ref{sec:model}) and are scored on the same test rows.}
\label{tab:nhanes_main_results}
\begin{tabular}{lcccccc}
\toprule
& \multicolumn{3}{c}{Raw} & \multicolumn{3}{c}{Smoothed} \\
\cmidrule(lr){2-4}\cmidrule(lr){5-7}
Model & \(x\) & \(y\) & \(z\) & \(x\) & \(y\) & \(z\) \\
\midrule
\multicolumn{7}{l}{\textit{One model for the whole day}} \\
\texttt{Linear} & 0.140 & 0.130 & 0.148 & 0.140 & 0.130 & 0.149 \\
\texttt{MLP}    & 0.331 & 0.320 & 0.343 & 0.332 & 0.320 & 0.343 \\
\texttt{LMM}    & 0.216 & 0.203 & 0.224 & 0.216 & 0.203 & 0.224 \\
\texttt{LMMNN}  & 0.395 & 0.384 & 0.427 & 0.397 & 0.386 & 0.428 \\
\midrule
\multicolumn{7}{l}{\textit{One model per bin}} \\
\texttt{Linear} & 0.269 & 0.259 & 0.289 & 0.269 & 0.259 & 0.289 \\
\texttt{MLP}    & 0.302 & 0.292 & 0.324 & 0.312 & 0.302 & 0.335 \\
\texttt{LMM}    & 0.412 & 0.404 & 0.435 & 0.418 & 0.410 & 0.444 \\
\texttt{LMMNN}  & \textbf{0.435} & \textbf{0.426} & \textbf{0.460} & \textbf{0.450} & \textbf{0.440} & \textbf{0.477} \\
\bottomrule
\end{tabular}
\end{table}

\begin{table}[t]
\centering
\caption{Raw test $R^2$ by hour, axis $x$, C2, cohorts G and H averaged. Left: whole-day fits; right: pointwise fits. Each hourly cell pools held-out rows in that hour; the full-day row pools all hours. These summaries differ from averages of bin-specific $R^2$. Additional temporal results are in the Supplemental Material.}
\label{tab:nhanes_hourly_r2}
\small
\begin{tabular}{lcccccccc}
\toprule
& \multicolumn{4}{c}{One model for the whole day} & \multicolumn{4}{c}{One model per bin} \\
\cmidrule(lr){2-5}\cmidrule(lr){6-9}
Hour & Linear & LMM & MLP & LMMNN & Linear & LMM & MLP & LMMNN \\
\midrule
00 & -0.032 & -0.070 & 0.021 & 0.079 & 0.015 & 0.217 & 0.023 & 0.210 \\
01 & -0.109 & -0.250 & 0.023 & 0.076 & 0.017 & 0.259 & 0.029 & 0.232 \\
02 & -0.447 & -0.766 & 0.008 & 0.017 & 0.009 & 0.226 & 0.012 & 0.202 \\
03 & -1.101 & -1.641 & 0.001 & -0.051 & 0.006 & 0.229 & 0.012 & 0.186 \\
04 & -1.220 & -1.667 & 0.007 & -0.020 & 0.008 & 0.273 & 0.022 & 0.244 \\
05 & -0.655 & -0.845 & 0.028 & 0.080 & 0.019 & 0.303 & 0.046 & 0.281 \\
06 & -0.138 & -0.153 & 0.056 & 0.106 & 0.032 & 0.292 & 0.049 & 0.269 \\
07 & 0.022 & 0.085 & 0.092 & 0.157 & 0.044 & 0.293 & 0.071 & 0.290 \\
08 & -0.019 & 0.074 & 0.133 & 0.197 & 0.057 & 0.275 & 0.092 & 0.292 \\
09 & -0.054 & 0.056 & 0.165 & 0.240 & 0.070 & 0.262 & 0.116 & 0.294 \\
10 & -0.073 & 0.045 & 0.178 & 0.257 & 0.073 & 0.234 & 0.123 & 0.274 \\
11 & -0.083 & 0.050 & 0.208 & 0.293 & 0.086 & 0.252 & 0.148 & 0.306 \\
12 & -0.069 & 0.065 & 0.232 & 0.317 & 0.108 & 0.254 & 0.179 & 0.327 \\
13 & -0.057 & 0.084 & 0.227 & 0.318 & 0.103 & 0.252 & 0.175 & 0.325 \\
14 & -0.051 & 0.104 & 0.192 & 0.289 & 0.068 & 0.234 & 0.135 & 0.297 \\
15 & -0.018 & 0.132 & 0.192 & 0.287 & 0.070 & 0.229 & 0.139 & 0.295 \\
16 & 0.008 & 0.145 & 0.175 & 0.264 & 0.065 & 0.211 & 0.126 & 0.270 \\
17 & 0.027 & 0.163 & 0.174 & 0.258 & 0.068 & 0.204 & 0.125 & 0.260 \\
18 & 0.031 & 0.175 & 0.155 & 0.247 & 0.064 & 0.217 & 0.111 & 0.257 \\
19 & 0.033 & 0.182 & 0.120 & 0.216 & 0.054 & 0.223 & 0.079 & 0.232 \\
20 & 0.038 & 0.191 & 0.125 & 0.218 & 0.063 & 0.238 & 0.084 & 0.247 \\
21 & -0.029 & 0.125 & 0.119 & 0.222 & 0.065 & 0.258 & 0.085 & 0.267 \\
22 & -0.277 & -0.140 & 0.086 & 0.197 & 0.058 & 0.268 & 0.067 & 0.266 \\
23 & -0.985 & -0.883 & 0.059 & 0.152 & 0.043 & 0.295 & 0.056 & 0.277 \\
\midrule
Full day & 0.140 & 0.216 & 0.331 & 0.395 & 0.268 & 0.412 & 0.301 & 0.435 \\
\bottomrule
\end{tabular}
\end{table}

\subsubsection{Temporal structure of predictability}
\label{subsec:temporal_predictability}

The hourly results identify midday as the most predictable period for pointwise LMMNN. On axis $x$, its highest hourly $R^2$ is 0.327 during 12:00--13:00, followed by 0.325 during 13:00--14:00 (Table~\ref{tab:nhanes_hourly_r2}). The peak also occurs during 12:00--13:00 on axes $y$ and $z$, with $R^2=0.315$ and 0.355, respectively (Tables~\ref{tab:nhanes_hourly_r2_y} and~\ref{tab:nhanes_hourly_r2_z}). Performance rises through the morning and is generally lower in the late afternoon and evening. For example, axis-$x$ pointwise LMMNN decreases from 0.327 at midday to 0.232 during 19:00--20:00. These are descriptive comparisons on held-out days; the tables do not provide uncertainty intervals for differences between hours.

The benefit of a nonlinear mean also depends on the time of day. Pointwise LMMNN exceeds pointwise LMM in every hourly interval starting from 08:00 through 21:00 on all three axes. At 12:00--13:00, the LMMNN--LMM differences are 0.073, 0.066, and 0.080 on axes $x$, $y$, and $z$. In contrast, LMM performs better in every interval starting from 00:00 through 07:00, and again during 22:00--24:00. For example, during 03:00--04:00 on axis $x$, pointwise LMM gives $R^2=0.229$, compared with 0.186 for LMMNN. Thus the higher full-day $R^2$ of LMMNN does not imply an advantage at every hour. The nighttime results favour a simpler mean specification in this sample, although they do not establish whether the difference arises from overfitting, weaker covariate information, or other features of the data.


From a clinical perspective, these results suggest that the model is more useful for predicting expected daily activity patterns based on individual characteristics and previous observations than for capturing every activity throughout the day. The midday peak may reflect more consistent daytime behavior, although our analysis cannot determine whether it is related to work, meals, or exercise. Even during the most predictable hours, a substantial proportion of variability remains unexplained. Deviations from predicted activity patterns could potentially help identify changes in individual behavior or functional status, but their clinical relevance would require prospective validation, appropriate uncertainty quantification, and consideration of device wear and changes in daily routines.

Importantly, hourly $R^2$ measures predictive accuracy at different times of day, not the clinical or prognostic importance of those periods. Previous NHANES studies have linked distributional activity patterns to cardiovascular mortality~\citep{matabuena2022phenotypes,cho2024cardiovascular}, while functional approaches have examined associations with cancer mortality and overall mortality prediction~\citep{ghosal2023cure,ghosh2026mortality}. These findings highlight the potential value of analyzing complete daily activity trajectories, although whether our predicted profiles preserve such associations remains to be investigated. Thus, overall and hourly $R^2$ provide complementary information: the former summarizes predictive performance across the day, while the latter identifies periods when activity patterns are more or less predictable.

\section{Discussion and Final Comments}
\label{subsec:limitations}
This study explored how well high-resolution daily physical activity trajectories can be predicted from repeated NHANES accelerometry measurements using a deep learning functional model with random effects and covariate sets of varying complexity. Overall, the deep random-effects models outperformed the competing methods, including models without random effects and classical linear functional random-effects models. The prediction problem nevertheless remains challenging. The primary pointwise LMMNN reaches full-day $R^2$ values of 0.435--0.460 before postprocessing and 0.450--0.477 after postprocessing across the three axes, leaving substantial variability unexplained; incorporating random effects into personalized predictions increased the $R^{2}$  for both the deep learning and linear multilevel models. Looking more closely at the results, the temporal $R^2$ summaries show that relative model performance changes over the day (Section~\ref{subsec:temporal_predictability}). Nighttime comparisons can favour LMM even when LMMNN performs better over the full day.

The temporal analysis shows that predictive performance varies throughout the day. Pointwise LMMNN performs best around midday, with hourly $R^2$ peaking between 12:00 and 13:00 across all three axes, while the linear mixed-effects model performs better during nighttime and early morning hours. These differences suggest that nonlinear covariate effects and participant-specific information contribute differently over time, highlighting the importance of evaluating prediction across the full daily trajectory. Allowing the mean model to vary between linear and nonlinear specifications across the day could be explored in future work.

Our study addresses a different question from previous NHANES analyses that used physical activity to predict mortality~\citep{smirnova2020predictive,leroux2024mortality,matabuena2022phenotypes,cho2024cardiovascular,ghosh2026mortality}. Although daily activity patterns are informative about health outcomes, they may be difficult to predict from routine individual characteristics. Previous studies have examined associations between daily activity patterns and health outcomes, including cancer mortality using functional survival models~\citep{ghosal2023cure} and associations between 24-hour activity profiles and health~\citep{shim2023activity}. In contrast, our analysis focuses on predicting daily activity trajectories using individual characteristics and previous monitoring data. Whether these predictions retain the prognostic information contained in observed activity remains an open question.

One potential application of our framework is to establish personalized reference activity profiles for monitoring changes over time. Previous work on conditional reference regions for handgrip strength in NHANES has shown the importance of accounting for individual characteristics such as age~\citep{matabuena2023handgrip}. Similarly, personalized activity profiles could help identify deviations from expected behavior. However, distinguishing meaningful changes from normal day-to-day variability would require uncertainty quantification and prospective validation against clinical outcomes such as functional decline or incident disease.

The main strengths of our study are its large sample size and the incorporation of survey weights during estimation. However, several limitations remain. First, we consider only subject-specific functional random intercepts. More complex random-effects structures may be difficult to estimate with approximately 6--9 monitoring days per participant and would benefit from longer follow-up. Second, our analysis uses filtered and aggregated accelerometry measurements, which may be easier to predict than raw signals. Although preprocessing is consistent across models, further studies are needed to assess performance at different temporal resolutions and with less processed data.


Overall, our findings show that combining nonlinear population-level effects with subject-specific functional random effects improves the prediction of daily physical activity trajectories. Nevertheless, substantial variability remains unexplained, and the benefits of personalization differ across individuals and times of day. Future work will focus on developing personalized functional reference regions with uncertainty quantification, considering more flexible random-effects structures, and extending the framework to other longitudinal digital health measurements, including continuous glucose monitoring.

\section*{Acknowledgments}
We thank Rahul Mazumder for helpful discussions about the postprocessing procedure.

\bibliographystyle{plainnat}
\bibliography{references}

\appendix

\newpage

\end{document}